\documentclass[11pt]{article}
\usepackage[margin=1in]{geometry}
\usepackage{times}
\usepackage[compact]{titlesec}
\usepackage{amsfonts}
\usepackage{amsmath}
\usepackage{amsthm}
\usepackage{amssymb}
\usepackage{latexsym}
\usepackage{epic}
\usepackage{epsfig}
\usepackage{hyperref}
\usepackage{verbatim}
\usepackage[justification=centering]{caption}
\usepackage{color}
\usepackage{xcolor}
\allowdisplaybreaks[1]
\usepackage{natbib}
\usepackage{setspace}
\usepackage{derivative}
\usepackage{cancel}
\usepackage{array}
\usepackage{tabu}
\usepackage{pdfpages}
\usepackage{multicol}
\usepackage{graphicx}
\usepackage{subcaption}
\usepackage{mathtools}
\usepackage{multirow}
\usepackage{booktabs}
\usepackage{algorithm}
\usepackage{algorithmic}
\usepackage{adjustbox}
\usepackage{makecell}
\usepackage{siunitx}

\newcommand{\ci}[1]{{\tiny\color{black!45}#1}}
\newcommand{\est}[2]{\makecell[c]{#1\\[1pt]\ci{#2}}}
\providecommand{\Description}[1]{}

\setcitestyle{authoryear}
\let\cite\citep

\newtheorem{theorem}{Theorem} 
\newtheorem{corollary}{Corollary}
\newtheorem{lemma}{Lemma}
\newtheorem*{lemma*}{Lemma}
\newtheorem{proposition}{Proposition}

\newtheorem*{proposition*}{Proposition}

\newtheorem{definition}{Definition}

\newtheorem{example}[theorem]{Example}

\newtheorem*{conjecture*}{Conjecture}
\newtheoremstyle{nonindented}{1ex}{1ex}{}{}{\bfseries}{.}{.5em}{}
\newtheoremstyle{indented}{1ex}{1ex}{\itshape\addtolength{\leftskip}{0.6cm}\addtolength{\rightskip}{0.6cm}}{}{\bfseries}{.}{.5em}{}
\theoremstyle{nonindented}

\theoremstyle{indented}
\newtheorem*{direction*}{Research Direction}
\theoremstyle{plain}

\newcommand\blfootnote[1]{%
  \let\thefootnote\relax%
  \footnotetext{#1}%
  \let\thefootnote\svthefootnote%
}

\renewcommand{\hat}{\widehat}

\renewcommand{\bar}{\overline}

\def\min{\qopname\relax n{min}}
\def\max{\qopname\relax n{max}}

\def\argmax{\qopname\relax n{argmax}}

\newcommand{\eat}[1]{}

    \title{Coordinated Bidding Mechanism for Value Maximizers with Budget and ROI Constraints in Second Price Auctions}
    
\newcommand{\authorentry}[3]{%
  \parbox[t]{0.32\linewidth}{\centering
    #1\\[2pt]
    #2\\[2pt]
    {\small #3}}}
\newcommand{\authorgrid}{%
  \begin{minipage}{0.95\textwidth}
    \centering
    \authorentry{Xiaodong Liu}{Renmin University of China}{xiaodong.liu@ruc.edu.cn}\hfill
    \authorentry{Yuan Guo}{ByteDance Ltd.}{guoyuan.gy@bytedance.com}\hfill
    \authorentry{Yuanze Chen}{ByteDance Ltd.}{chenyuanze@bytedance.com}\par
    \vspace{1.5em}
    \authorentry{Lihua Zhang}{ByteDance Ltd.}{lihuaofpku@126.com}\hfill
    \authorentry{Jian Wu}{ByteDance Ltd.}{wujian@bytedance.com}\hfill
    \authorentry{Weiran Shen}{Renmin University of China}{shenweiran@ruc.edu.cn}
  \end{minipage}}
\author{\authorgrid}
\begin{document}
 
\begin{titlepage}

\date{}

\maketitle
\thispagestyle{empty}    
    
\begin{abstract}
We study coordinated auto-bidding for buyers with individual budgets and return-on-investment (ROI) constraints in repeated second-price auctions. When several buyers are managed by the same auto-bidder, independent bidding can cause a losing buyer's bid to raise the winner's payment without changing the winner. To solve this problem, we construct a coordinated bidding mechanism. Our mechanism submits only the highest bid among the managed buyers and allocates the resulting payment saving using a Shapley-value rule based on each buyer's contribution. To prevent credits generated by current bids from affecting those same bids, we divide the auction horizon into consecutive blocks. Each buyer's allocated share is recorded as credit that becomes available in the next block and can offset future cash payments. We then extend the mechanism to an online setting with a pacing policy that uses available credit and actual cash payments to update subsequent bids. The online mechanism ensures each buyer's budgets on every realized sequence and have a guarantee of cumulative ROI violation. In synthetic experiments, the mechanism raises mean value for the managed buyers by 7.611\% relative to independent bidding. A 17-day A/B test at a major advertising platform shows a 2.2\% increase in advertiser value under coordinated bidding.

\end{abstract}

    %  A decision maker is deciding between an active action (e.g., purchase a house, invest certain stock) and a passive action.  The payoff of the active action depends on the buyer's private type and also an unknown state of nature. 
    %  An information seller can design experiments to reveal information about the realized state to the decision maker, and  would like to maximize profit from selling such information.  We  fully characterize, in closed-form, the revenue-optimal information selling mechanism for the seller.
    %     After eliciting the buyer's type, the optimal mechanism charges the buyer an upfront payment and then simply reveals whether the realized state passed a certain threshold or not. The optimal mechanism features both price discrimination and information discrimination. 
    %   The special buyer type who is a-priori indifferent between the active and passive action benefits the most from participating the mechanism.
       
\end{titlepage}
% \begin{frontmatter}

    % \runtitle{Optimal Pricing of Information}
    
%     \begin{aug}
%         % use \particle for den|der|de|van|von (only lc!)
%         % [id=?,addressref=?,corref]{\fnms{}~\snm{}\ead[label=e?]{}\thanksref{}}
%         %
%         %% e-mail is mandatory for each author
%         %
%         %%% initials in fnms (if any) with spaces
%         %
%         \author[id=au1,addressref={add1}]{\fnms{Shuze}~\snm{Liu}\ead[label=e1]{sl5nw@virginia.edu}}
%         \author[id=au2,addressref={add2}]{\fnms{Weiran}~\snm{Shen}\ead[label=e2]{shenweiran@ruc.edu.cn}}
%         \author[id=au3,addressref={add1}]{\fnms{Haifeng}~\snm{Xu}\ead[label=e3]{hx4ad@virginia.edu}}
%         %%%%%%%%%%%%%%%%%%%%%%%%%%%%%%%%%%%%%%%%%%%%%%
%         %% Addresses                                %%
%         %%%%%%%%%%%%%%%%%%%%%%%%%%%%%%%%%%%%%%%%%%%%%%
%         \address[id=add1]{%
% %            \orgdiv{Department of Computer Science},
%             \orgname{University of Virginia}}
        
%         \address[id=add2]{%
% %            \orgdiv{Department of the Second and Third Authors},
%             \orgname{Renmin University of China}}
%     \end{aug}
    
    %% Put support info here.  Reminder: do not thank the handling coeditor anonymously or by name

    % \begin{keyword}
    %     % \kwd{\color{red} Information Pricing}
    %     \kwd{Selling information}
    %     \kwd{mechanism design}
    %     \kwd{threshold experiments}
    %     \kwd{mixed virtual values}
    % \end{keyword}
    
% \end{frontmatter}

% \sz{
% econometrica requirements:
% 45 pages published 
% 25 online appendix

% %Related econometrica journal:
% %\url{https://onlinelibrary.wiley.com/doi/abs/10.3982/ECTA13251}
% %\url{https://onlinelibrary.wiley.com/doi/abs/10.3982/ECTA17260}
% }

\section{Introduction}

Auto-bidding allows advertisers to submit budgets and return-on-investment (ROI) targets while the platform uses auto-bidders help them optimize their bids on their behalf. A single auto-bidder may manage multiple campaigns or advertiser accounts that are eligible for the same auction. We refer to each independently constrained campaign or account as a buyer. Although these buyers have separate objectives and constraints, the auto-bidder can coordinate their bids when they compete against bidders outside the managed group. This creates an opportunity to reduce payments, but also raises a question: how should the benefits of coordination be shared and incorporated into future bidding?

In second-price auctions, independent bidding can create unnecessary competition within the managed group. A losing internal bid may raise the winner's payment without affecting which ad is selected. For a fixed set of base bids, submitting only the highest internal bid preserves the allocation and weakly reduces the auction payment. The challenge extends beyond this immediate saving. Buyers operate over many auctions, and the resources they retain currently affect how they bid in the future. How savings are distributed, therefore, matters both for the division of coordination benefits and for subsequent bidding decisions.

We construct a coordinated bidding mechanism for buyers with individual budgets and ROI constraints. Before each auction, the auto-bidder computes a base bid for every managed buyer. The mechanism submits only the highest internal base bid, preserving the winner that would be selected if all base bids were submitted. To divide the resulting payment saving, we consider how much each subset of buyers could save by coordinating its bids while the other bids remain fixed. A Shapley-value rule uses these contributions to allocate the saving among buyers.

Savings matter beyond the auction in which they arise. We record each buyer's allocated saving in a credit account and divide the auction horizon into consecutive blocks. Credit earned in one block becomes available in the next block, when it can offset cash payments. This timing prevents a bid from using credit generated by that same bid. We then develop an online pacing algorithm that uses current values and available credit to form bids and uses actual cash payments to update subsequent bids.

For fixed base bids, we show that the sharing rule gives equal credit to buyers with equal contributions, gives no credit to buyers who do not contribute, and gives every subset at least the saving it could generate through its own coordination. We show that each buyer's allocated savings are either used to reduce a later cash payment or remain in its credit account. The online algorithm keeps cash spending within each buyer's budget on every realized auction sequence and bounds the cumulative ROI violation. 

We evaluate the mechanism in synthetic experiments and an online A/B test. In the synthetic experiment, our mechanism, which we call Shapley credit (SC), increases mean coalition value by $7.611\%$ relative to independent bidding. Simple bid rotation obtains most of this aggregate gain. To examine the role of savings allocation, we separately compare winner-only, equal, and Shapley credit under common pacing and delay settings. This matched ablation measures value, credit compensation, and the ROI violation. SC achieves $0.314\%$ higher mean coalition value than winner-only credit, although the improvement does not extend to every buyer, and some buyer--instance pairs exhibit  ROI violation. Finally, a 17-day online A/B test shows a $2.2\%$ increase in advertiser value for the complete mechanism relative to independent bidding under a major online advertising system.

Our contributions are as follows.
\begin{enumerate}
    \item We develop a coordinated auto-bidding mechanism for buyers with separate budgets and ROI constraints. It combines bid rotation, Shapley-value sharing, delayed credits, and a credit-combined pacing algorithm.

    \item We establish the sharing rule's allocation properties and show that each buyer's allocated credit is either used to reduce a later cash payment or remains in the credit account. We also prove budget control and a bound on cumulative ROI violation for the online algorithm

    \item We evaluate the  mechanism in synthetic experiments and an online A/B test. A matched ablation examines how different sharing rules affect buyer value, credit use, and ROI violations.
\end{enumerate}

\subsection{Related Work}

Research on auto-bidding studies value-maximizing buyers with budget and ROI constraints, including uniform bidding and equilibrium behavior~\cite{aggarwal2019autobidding,liu2023auto}, online pacing policies~\cite{balseiro2019learning,feng2023online}, and broader auction and constraint settings~\cite{castiglioni2023online,deng2025no}. \citet{aggarwal2024auto} survey auto-bidding and auction design. Our setting considers several buyers managed by one auto-bidder whose bids can affect one another's payments.

Coordination in auction has been studied through bidding rings, bid rotation, and side payments~\cite{graham1987collusive,mailath1991collusion,mcafee1992bidding,lopomo2011bidder,romano2022power}, as well as coordination without direct transfers~\cite{decarolis2020marketing,decarolis2023bid}. \citet{chen2023coordinated} develop hybrid pacing mechanism for repeated second-price auctions, and \citet{guan2025coordination} study coordination for ROI-constrained value maximizers. Our mechanism allocates payment savings according to buyers' contributions and makes their shares usable through credit accounts. These accounts are related to bank-account mechanisms in dynamic mechanism design~\cite{mirrokni2016dynamic,mirrokni2020non}, but the balances here arise from auction payment savings and cannot be withdrawn as cash.

\section{Model}
\label{sec:model}

An auto-bidder manages a set of $n$ internal buyers, $\mathcal N=\{1,\ldots,n\}$, over $T$ single-slot second-price auctions. Each buyer represents a campaign or advertiser account with its own budget and return-on-investment (ROI) constraint. The auto-bidder computes base bids for these buyers, coordinates them via a coordinate bidding mechanism. Bidders outside the managed coalition bid independently.

\subsection{Auction Rule and Buyer Objectives}

In round $t$, let $a_{\cdot,t}\in\mathbb R_+^n$ denote the submitted bids of the internal buyers, where $a_{i,t}$ is buyer $i$'s bid, and let $d_t\in\mathbb R_+$ be the highest external bid. The highest internal bidder is
\begin{align*}
    i_t^*(a_{\cdot,t})
    =\min\!\left\{\argmax_{i\in\mathcal N}a_{i,t}\right\},
\end{align*}
where ties among internal buyers are broken by the smallest index. Ties between the highest internal bid and $d_t$ are broken in favor of the external bidder. Thus, internal buyer $i$ receives the allocation
\begin{align*}
    x_{i,t}(a_{\cdot,t},d_t)
    =\mathbf 1\!\left\{
        i=i_t^*(a_{\cdot,t})
        \text{ and }a_{i,t}>d_t
      \right\}.
\end{align*}
An internal winner pays the highest competing bid:
\begin{align*}
    p_{i,t}(a_{\cdot,t},d_t)
    =x_{i,t}(a_{\cdot,t},d_t)
      \max\!\left\{d_t,
      \max_{j\in\mathcal N\setminus\{i\}}a_{j,t}\right\},
\end{align*}
with the convention $\max\emptyset=0$. Under independent bidding, all internal base bids are submitted to the auction. 

% The coordinated mechanism instead selects which base bid to submit and distributes the resulting payment savings as credit, as described in Section~\ref{sec:cooperative}.

For each buyer $i\in\mathcal N$ and round $t$, the value
$v_{i,t}\in[0,1]$ is independently drawn from a distribution
$F_i$ with density $f_i$. External bids $(d_t)_{t=1}^T$
are independent across rounds and independent of the buyers'
values. We write $v_{\cdot,t}=(v_{1,t},\ldots,v_{n,t})$
for the value profile and $v_{-i,t}$ for the profile excluding
buyer $i$. Values are observed before bidding. All offline definitions and guarantees are stated for a fixed realization of $(v_{\cdot,t},d_t)_{t=1}^T$.

Following the auto-bidding literature, each buyer seeks to
maximize total value subject to a cash budget and a minimum
ROI requirement~\cite{liu2023auto,balseiro2021landscape,
alimohammadi2023incentive}.
Buyer $i$ specifies parameters $\theta_i=(\rho_i,\gamma_i)$,
where $\rho_i>0$ is its budget per round and $\gamma_i\ge1$
is its target ROI. Let $V_i$ and $P_i$ denote its total value
and total payment over the horizon. The buyer maximizes
$V_i$ subject to
\begin{align}
    P_i\le T\rho_i,\qquad V_i\ge\gamma_iP_i.
    \label{eq:reported_feasibility}
\end{align}
These preferences can be represented by the utility
\begin{align}
U_i(V_i,P_i;\theta_i)=
\begin{cases}
V_i,
& \text{if }P_i\le T\rho_i
  \text{ and }V_i\ge\gamma_iP_i,\\
-\infty,
& \text{otherwise.}
\end{cases}
\label{eq:utility}
\end{align}
The specified parameters are used throughout bidding updates. 

% Under the conditions stated in
Section~\ref{sec:individual}, the online algorithm ensures
the budget and bounds the cumulative ROI violation.

\subsection{Independent Bidding}
\label{subsec:individual_benchmark}

Independent bidding provides a benchmark. Fix buyer $i$ and the bids submitted by the other internal
buyers. The highest competing bid defines buyer $i$'s payment threshold:
\begin{align}
    g_{i,t}(a_{-i,t},d_t)
    =\max\!\left\{d_t,
      \max_{j\in\mathcal N\setminus\{i\}}a_{j,t}\right\}.
    \label{eq:threshold}
\end{align}
Buyer $i$ wins when its bid exceeds $g_{i,t}$ and loses when its bid falls below $g_{i,t}$. Equality is resolved
by the tie-breaking rule above. Whenever buyer $i$ wins, it pays $g_{i,t}$. This threshold is observed only after the auction ends.

Fix buyer $i$'s constraints $(\rho_i,\gamma_i)$ and a realized threshold sequence $g_{i,1:T}$. Define the normalized value $\hat v_{i,t}=v_{i,t}/\hat\gamma_i$. Maximizing the normalized value is equivalent to maximizing the total value because $\gamma_i$ is fixed. The full-horizon benchmark allows fractional allocations
and is given by the linear program
\begin{align}
\label{IP:linear}
\begin{aligned}
\max_{x_{i,\cdot}}\quad
    &\sum_{t=1}^T x_{i,t}\hat v_{i,t}\\
\text{s.t.}\quad
    &\sum_{t=1}^T x_{i,t}g_{i,t}\le T\hat\rho_i,\\
    &\sum_{t=1}^T x_{i,t}(\hat v_{i,t}-g_{i,t})\ge0,\\
    &0\le x_{i,t}\le1,
      \qquad t=1,\ldots,T.
\end{aligned}
\end{align}
The first constraint limits total payment to the budget. The second imposes the ROI requirement: multiplying it by $\gamma_i$ gives total value at least $\gamma_i$ times total payment.

Let $\mu_i\ge0$ and $\lambda_i\ge0$ be the dual variables
associated with the budget and ROI constraints, respectively.
The dual problem is
\begin{align*}
\min_{\mu_i,\lambda_i,\delta_{i,\cdot}}\quad
    &T\hat\rho_i\mu_i+\sum_{t=1}^T\delta_{i,t}\\
\text{s.t.}\quad
    &\delta_{i,t}\ge
      (1+\lambda_i)\hat v_{i,t}
      -(\mu_i+\lambda_i)g_{i,t},
      \quad t=1,\ldots,T,\\
    &\mu_i\ge0,\quad\lambda_i\ge0,\quad\delta_{i,t}\ge0.
\end{align*}
For fixed dual variables, the contribution of allocating
round $t$ to the Lagrangian is
$(1+\lambda_i)\hat v_{i,t}-(\mu_i+\lambda_i)g_{i,t}$.
Let $(\mu_i^*,\lambda_i^*)$ be an optimal dual solution
with $\mu_i^*+\lambda_i^*>0$. This contribution is
nonnegative exactly when
\begin{align*}
    \frac{1+\lambda_i^*}{\mu_i^*+\lambda_i^*}\hat v_{i,t}
    \ge g_{i,t}.
\end{align*}
This condition motivates the proportional base-bid rule
\begin{align}
    b_{i,t}
    =\frac{1+\lambda_i^*}{\mu_i^*+\lambda_i^*}\hat v_{i,t}
    =\frac{1+\lambda_i^*}
      {(\mu_i^*+\lambda_i^*)\hat\gamma_i}v_{i,t}.
    \label{eq:offline_base_bid}
\end{align}
The derivation conditions on the other buyers' bids.
We use~\eqref{eq:offline_base_bid} as the base-bid rule
for the independent-bidding benchmark and as a building
block of the coordinated mechanism.
Let $\theta=(\theta_i)_{i\in\mathcal N}$ and let $b(\theta)$ denote the full sequence of base bids produced by the platform's buyer-level algorithms.
Although these algorithms operate separately, the buyers' payments remain coupled through the second-price rule.
In particular, a losing internal bid above $d_t$ can raise the winner's payment without changing the allocation.

% \subsection{Coordinated Bidding}
% \label{subsec:mechanism_definitions}
% A coordinated mechanism uses the specified constraint profile $\theta=(\theta_i)_{i\in\mathcal N}$ to compute base bids, submitted bids, allocations, payments. Bid rotation determines which base bid is submitted, and a sharing rule allocates the resulting payment saving. Credit earned in one block becomes available in a later block. We evaluate contribution fairness on each realized base-bid profile and separately evaluate the value obtained by each buyer over the bidding horizon.

% To define the participation benchmark, consider buyer $i$ leaving out of coordination. Buyer $i$ then uses the independent-bidding benchmark, while the remaining buyers are coordinated over the reduced set
% $\mathcal N\setminus\{i\}$. Let $V_i^{\mathrm{out}}(\theta)$ and $P_i^{\mathrm{out}}(\theta)$ denote buyer $i$'s value and payment in this outcome.

% \begin{definition}[Individual rationality]
% \label{def:IR}
% A coordinated mechanism is individually rational (IR) if participation weakly dominates opting out. For every realized path, every type profile
% $\theta$, and every buyer $i$,
% \begin{align*}
% U_i\!\left(
%     V_i^{\mathrm C}(\theta),P_i^{\mathrm C}(\theta);\theta_i
% \right)
% \ge
% U_i\!\left(
%     V_i^{\mathrm{out}}(\theta),P_i^{\mathrm{out}}(\theta);\theta_i
% \right).
% \end{align*}
% \end{definition}

\subsection{Coordinated Bidding}
\label{subsec:mechanism_definitions}

A coordinated mechanism uses the constraint profile
$\theta=(\theta_i)_{i\in\mathcal N}$ to compute base bids,
select submitted bids, and determine allocations, payments,
and credits. Bid rotation submits the highest internal
base bid, and a sharing rule distributes the resulting
payment savings. Each buyer's share becomes available as credit in the next block and can offset future payments. Delaying credit availability prevents current bids from depending on the savings they generate and allows available credit to enter subsequent bid updates.
We evaluate contribution fairness for each realized
base-bid profile and buyer value over the full bidding horizon.

To define the participation benchmark, consider buyer $i$
opting out of coordination. Buyer $i$ then follows the
independent-bidding benchmark, while the remaining buyers
coordinate within the reduced group
$\mathcal N\setminus\{i\}$.
Let $V_i^{\mathrm{out}}(\theta)$ and
$P_i^{\mathrm{out}}(\theta)$ denote buyer $i$'s total
value and payment in this outcome.
Similarly, let $V_i^{\mathrm C}(\theta)$ and
$P_i^{\mathrm C}(\theta)$ denote its total value and
payment when it participates in coordination.

\begin{definition}[Individual rationality]
\label{def:IR}
A coordinated mechanism is individually rational (IR)
if every buyer obtains at least as much utility by
participating as by opting out. Formally, for every
realized path, every parameter profile $\theta$,
and every buyer $i$,
\begin{align*}
U_i\!\left(
    V_i^{\mathrm C}(\theta),P_i^{\mathrm C}(\theta);\theta_i
\right)
\ge
U_i\!\left(
    V_i^{\mathrm{out}}(\theta),
    P_i^{\mathrm{out}}(\theta);\theta_i
\right).
\end{align*}
\end{definition}

\section{Cooperative Bidding Mechanism}
\label{sec:cooperative}

The mechanism combines bid rotation, contribution-based sharing, and delayed credit accounts. We divide the auction horizon into consecutive blocks. In each auction, the mechanism submits the highest internal base bid and distributes the payment saving as credit. Credit earned in one block becomes available in the next block, when it can be used to compensate payment.

Section~\ref{sec:individual} develops a pacing algorithm for this process. The allocation and accounting properties established here apply to any base-bid policy that follows the same mechanism rules.

The auto-bidder coordinates the managed coalition $\mathcal N$.
To determine how savings should be shared, we consider the saving that each subset $\mathcal C\subseteq\mathcal N$ could generate at the current base bids. Proofs and additional allocation
identities appear in Appendix~\ref{app:cooperative}.

\subsection{Bid Selection and Payment Savings}
\label{subsec:bid_rotation}

Let $b_{\cdot,t}$ denote the nonnegative internal base bids in
round $t$. These bids determine both the buyer selected to
represent the group and the payment that would arise under
independent bidding.

\begin{definition}[Bid rotation]
Let
$i_t^*=\min\{\argmax_{i\in\mathcal N}b_{i,t}\}$,
with ties resolved as in Section~\ref{sec:model}.
Bid rotation submits
\begin{align}
    b^{\mathrm C}_{i,t}
    =b_{i,t}\mathbf 1\{i=i_t^*\}.
    \label{eq:rotation}
\end{align}
\end{definition}

Throughout this section, $g_{i,t}$ is the threshold in \eqref{eq:threshold}, computed from the base bids before rotation.

\begin{lemma}[Effect of bid rotation]
\label{lemma:bid_rotation}
For every base-bid profile, bid rotation preserves the internal
allocation obtained by submitting all base bids independently.
If an internal buyer wins, the payment to the external auction
decreases from $g_{i_t^*,t}$ to $d_t$.
Otherwise, an external bidder wins under both bid profiles.
\end{lemma}

Let $b_{(2),t}$ be the second-highest internal base bid,
with $b_{(2),t}=0$ when $n=1$.
Define the total payment saving $S_t$ and buyer $i$'s
capped contribution $e_{i,t}$ as
\begin{align}
    S_t&=(b_{(2),t}-d_t)_+,\qquad
    e_{i,t}
    =\bigl(\min\{b_{i,t},b_{(2),t}\}-d_t\bigr)_+.
    \label{eq:capped_contribution}
\end{align}
The second-highest base bid determines the internal competition
that raises the auction payment. A bid above this level cannot
contribute additional savings, which explains the cap in
$e_{i,t}$. Losing buyers can still contribute: suppressing their
bids may be necessary to reduce the payment to $d_t$.

Let $\mathcal K_t=\{i:b_{i,t}>d_t\}$ and
$K_t=|\mathcal K_t|$. When $K_t\ge2$, order these buyers as
$b_{k_1,t}\ge\cdots\ge b_{k_{K_t},t}>d_t$,
using the fixed tie-breaking rule, and set
$b_{k_{K_t+1},t}=d_t$.

\begin{definition}[Saved-payment game]
\label{def:saved_payment_game}
For a coalition $\mathcal C\subseteq\mathcal N$, let
$\widetilde v_t(\mathcal C)$ be the reduction in the payment
to the external auction when the coalition submits only its
highest base bid and buyers outside the coalition keep their
base bids. The empty coalition leaves all bids unchanged.
When $K_t\ge2$,
\begin{align}
    \widetilde v_t(\mathcal C)
    =\sum_{\ell=2}^{K_t}
    \bigl(b_{k_\ell,t}-b_{k_{\ell+1},t}\bigr)
    \mathbf 1\{\{k_1,\ldots,k_\ell\}\subseteq\mathcal C\}.
    \label{eq:saved-game}
\end{align}
When $K_t<2$, $\widetilde v_t(\mathcal C)=0$
for every coalition.
\end{definition}

Equation~\eqref{eq:saved-game} divides the total saving
into price layers. The layer between $b_{k_{\ell+1},t}$
and $b_{k_\ell,t}$ can be removed only when all of the
top $\ell$ buyers coordinate. This identifies the buyers
whose participation is needed to generate each part of
the saving.

\subsection{Contribution-Based Saving Sharing}
\label{subsec:payment_saving_shapley_value}

We use the Shapley value~\cite{shapley1953value} to allocate
the payment saving. Its efficiency, symmetry, null-player,
and additivity axioms imply a simple rule: divide each
removable price layer equally among the buyers whose
participation is required to remove it.
Summing these shares gives each buyer's credit.

\begin{theorem}[Contribution-based saving allocation]
\label{thm:shapley_value}
When $K_t\ge2$, the Shapley allocation of the
saved-payment game is
\begin{align}
    \phi_{k_r,t}
    =\sum_{\ell=\max\{2,r\}}^{K_t}
    \frac{b_{k_\ell,t}-b_{k_{\ell+1},t}}{\ell},
    \qquad r=1,\ldots,K_t.
    \label{eq:closed_form_shapley}
\end{align}
Every buyer outside $\mathcal K_t$ receives zero credit,
and the allocation distributes the full saving:
\begin{align}
    \sum_{i\in\mathcal N}\phi_{i,t}
    =\widetilde v_t(\mathcal N)
    =b_{k_2,t}-d_t.
    \label{eq:shapley_efficiency}
\end{align}
When $K_t<2$, every buyer receives zero credit.
\end{theorem}

All credits can be computed in $O(n\log n)$ time by
sorting the base bids and scanning the price layers.
Appendix~\ref{app:cooperative} provides the general
Shapley formula and the computation details.

\subsection{Delayed Credit Account}
\label{subsec:credit_account}

The mechanism records each buyer's share of the savings
in a credit account. Let
$x_{i,t}^{\mathrm C}
=x_{i,t}(b_{\cdot,t}^{\mathrm C},d_t)$
denote the allocation after rotation.
The winner's \emph{gross charge} is
$x_{i,t}^{\mathrm C}g_{i,t}$, equal to the payment it
would have made under independent submission of the same
base bids. The actual payment to the external auction is
$x_{i,t}^{\mathrm C}d_t$.
The difference funds the credits allocated to the buyers:
\begin{align}
    \sum_i x_{i,t}^{\mathrm C}g_{i,t}
    =\sum_i x_{i,t}^{\mathrm C}d_t
    +\sum_i\phi_{i,t}.
    \label{eq:credit_accounting_identity}
\end{align}
Previously earned credit can offset the gross charge,
reducing the cash collected from the winner.

Partition the horizon into consecutive blocks
$\mathcal T_1,\ldots,\mathcal T_M$, with
$L_m=|\mathcal T_m|$.
We analyze the mechanism from initialization, with
$C_i^0=0$. Let $C_i^m$ be buyer $i$'s credit balance
at the end of block $m$, so that
$c_i^m=C_i^{m-1}$ is the credit available at the start
of that block. Its total gross charge in block $m$ is
\[
    Q_i^m
    =\sum_{t\in\mathcal T_m}
      x_{i,t}^{\mathrm C}g_{i,t}.
\]
Because available credit is used before cash, its cash
payment is
\begin{align}
    P_i^m=(Q_i^m-c_i^m)_+.
    \label{eq:offline_block_payment}
\end{align}
The ending balance consists of unused credit and newly
earned credit:
\begin{align}
    C_i^m=(c_i^m-Q_i^m)_+
    +\sum_{t\in\mathcal T_m}\phi_{i,t}.
    \label{eq:credit_transition}
\end{align}

Credit earned in block $m$ becomes available only in
block $m+1$. Thus, current bids can use previously
earned credit but cannot depend on the savings they
themselves generate. This removes the circular dependency
between current bidding and credit allocation.
Credit cannot be withdrawn as cash. Any credit remaining after the $T$ auctions stays in the account and is not counted as advertiser value over this horizon.

Within a block, let $c_{i,t}^{\mathrm{rem}}$ denote
buyer $i$'s remaining spendable credit and $B_{i,t}$
its remaining cash budget. The mechanism limits its
base bid to
\begin{align}
    b_{i,t}\le B_{i,t}+c_{i,t}^{\mathrm{rem}}.
    \label{eq:mechanism_affordability}
\end{align}
For a gross charge
$q_{i,t}=x_{i,t}^{\mathrm C}g_{i,t}$,
the mechanism redeems
$u_{i,t}=\min\{c_{i,t}^{\mathrm{rem}},q_{i,t}\}$
and collects the remaining amount in cash:
$p_{i,t}=q_{i,t}-u_{i,t}$.
A winning buyer's gross charge is at most its base bid,
so~\eqref{eq:mechanism_affordability} ensures that its
cash payment does not exceed $B_{i,t}$.
Available credit therefore supports bidding while
preserving the cash-budget limit.

\subsection{Properties of Credit Sharing}
\label{subsec:contribution_fairness}

The capped contribution in~\eqref{eq:capped_contribution}
equals the reduction in the grand coalition's saving
when buyer $i$ no longer participates:
\[
    e_{i,t}
    =\widetilde v_t(\mathcal N)
    -\widetilde v_t(\mathcal N\setminus\{i\}).
\]
The following proposition relates this contribution
to the credit the buyer receives.

\begin{proposition}[Contribution fairness]
\label{prop:contribution_fairness}
If $K_t\ge2$, then
\begin{align}
    \frac{e_{i,t}}{K_t}
    \le\phi_{i,t}
    \le\frac{e_{i,t}}{2}.
    \label{eq:contribution_bounds}
\end{align}
For any buyers $i,j$ with $e_{i,t}\ge e_{j,t}$,
\begin{align}
    \frac{e_{i,t}-e_{j,t}}{K_t}
    \le\phi_{i,t}-\phi_{j,t}
    \le\frac{e_{i,t}-e_{j,t}}{2}.
    \label{eq:contribution_difference}
\end{align}
If $K_t<2$, all contributions and credits are zero.
Consequently, buyers with zero contribution receive
no credit, buyers with equal contributions receive
equal credit, and buyers with larger contributions
receive at least as much credit on the same
base-bid profile.
\end{proposition}

\paragraph{Coalitional entitlements.}
\label{subsec:core_stability}

For a fixed base-bid profile, an allocation lies in
the core if it distributes the full saving and gives
every coalition at least the saving that coalition
can generate on its own. The Shapley allocation
satisfies these requirements.

\begin{theorem}[Fixed-profile core allocation]
\label{thm:core}
For every round $t$ and every coalition
$\mathcal C\subseteq\mathcal N$,
\begin{align*}
    \sum_{i\in\mathcal C}\phi_{i,t}
    \ge\widetilde v_t(\mathcal C),
\end{align*}
with equality for $\mathcal C=\mathcal N$.
\end{theorem}

\begin{example}[Why the sharing rule matters]
\label{ex:contribution_fairness}
Suppose the base bids are $(10,7,4,2)$ and $d_t=3$.
The total saving is $4$, and the capped contributions
are $(4,4,1,0)$.
Winner-only sharing, equal sharing, and Shapley sharing
allocate this saving as
\begin{align*}
    (4,0,0,0),\qquad
    (1,1,1,1),\qquad
    (11/6,11/6,1/3,0),
\end{align*}
respectively.

The coalition formed by the top two buyers can save $3$
but receives only $2$ under equal sharing, so the equal
allocation lies outside the core.
Winner-only sharing lies in the core because every
coalition with a positive saving contains the winner
and can save at most $4$. However, it gives no credit
to the runner-up, whose capped contribution equals
the winner's.
Shapley sharing lies in the core, treats the top two
contributors equally, and gives no credit to the
fourth buyer, whose bid does not contribute to
the saving.
\end{example}

Define the aggregate game
$\widetilde v_m(\mathcal C)=\sum_{t\in\mathcal T_m}\widetilde v_t(\mathcal C)$
and the block allocation $\Phi_i^m=\sum_{t\in\mathcal T_m}\phi_{i,t}$. Write $\Phi^m=(\Phi_i^m)_{i\in\mathcal N}$.

\begin{corollary}[Block-level core stability]
\label{cor:block_core}
For each block, $\Phi^m$ is the Shapley value of
$(\mathcal N,\widetilde v_m)$ and belongs to its core.
\end{corollary}

\begin{corollary}[Preservation of credit entitlements]
\label{cor:credit_entitlements}
Let $R_i^m=\min\{c_i^m,Q_i^m\}$ and
$R_i^{1:M}=\sum_mR_i^m$ be redeemed credit. Then
\begin{align}
R_i^{1:M}+C_i^M=\sum_{t=1}^T\phi_{i,t}.
\label{eq:credit_entitlement_identity}
\end{align}
For every $\mathcal C\subseteq\mathcal N$,
\begin{align}
\sum_{i\in\mathcal C}(R_i^{1:M}+C_i^M)
\ge\sum_{t=1}^T\widetilde v_t(\mathcal C),
\label{eq:credit_entitlement_core}
\end{align}
with equality for the grand coalition. At every prefix of the horizon,
cumulative cash collected equals cumulative payments to the external
auction plus total outstanding credit, including credit earned in the
current block that is not yet available for use. At the end of block
$m$, total outstanding credit is $\sum_i C_i^m$.
\end{corollary}

Every allocated unit is therefore either redeemed or retained in the
account. The coalition comparison holds the realized base-bid path
fixed; it does not evaluate the bidding paths buyers might generate
if they left the mechanism. Outstanding credit remains available
for future use and is not counted as realized advertiser value.

\subsection{Bidding with Credit}
\label{subsec:credit_adjusted_benchmark}

Credit enters the bidding problem by reducing the cash needed to cover
a gross charge. We describe this effect through a blockwise allocation
benchmark, analogous to the independent-bidding benchmark in
Section~\ref{subsec:individual_benchmark}.
Fix buyer $i$, block $m$, the specified parameters
$\hat\theta_i=(\hat\rho_i,\hat\gamma_i)$, the realized thresholds, and
the credit $c_i^m$ available at the block's start. Let
$\hat v_{i,t}=v_{i,t}/\hat\gamma_i$. The blockwise hindsight problem is
\begin{align}
\label{eq:credit_adjusted_block}
\begin{aligned}
\max\quad &\sum_{t\in\mathcal T_m}x_{i,t}\hat v_{i,t}\\
\text{s.t.}\quad
&\sum_{t\in\mathcal T_m}x_{i,t}g_{i,t}
\le L_m\hat\rho_i+c_i^m,\\
&\sum_{t\in\mathcal T_m}x_{i,t}(\hat v_{i,t}-g_{i,t})+c_i^m\ge0,\\
&0\le x_{i,t}\le1,\qquad t\in\mathcal T_m.
\end{aligned}
\end{align}
The first constraint is equivalent to a cash budget
$(\sum_t x_{i,t}g_{i,t}-c_i^m)_+\le L_m\hat\rho_i$.
For nonnegative values, the second constraint is equivalent to the
cash-based ROI requirement
$\sum_t x_{i,t}v_{i,t}\ge
\hat\gamma_i(\sum_t x_{i,t}g_{i,t}-c_i^m)_+$, as stated in the model. Thus, credit allows the buyer to cover a larger gross charge under
the same cash-budget and ROI requirements. The benchmark allows
fractional allocations. For the online value comparison, we further
exclude rounds that the buyer cannot win at the bid cap.

With budget and ROI dual variables $\mu_i,\lambda_i\ge0$, the
reduced value of allocating round $t$ is
$(1+\lambda_i)\hat v_{i,t}-(\mu_i+\lambda_i)g_{i,t}$.
For $\mu_i+\lambda_i>0$, its sign is determined by the threshold bid
in~\eqref{eq:offline_base_bid}. Credit changes the feasible allocation and the optimal multipliers,
while preserving this form of the threshold bid. This structure
motivates the pacing policy in Section~\ref{sec:individual}.
Attaining the LP optimum may still require fractional allocations
at zero reduced value. The benchmark holds thresholds and available
credit fixed, so its scope is a buyer's allocation within a block;
it does not jointly optimize all buyers' bids and future credit.

\section{Online Pacing Algorithm}
\label{sec:individual}

We implement the mechanism through an adaptive pacing algorithm that generates base bids from current values, remaining cash, and available credit. Bid rotation, savings allocation, and the credit accounts follow Section~\ref{sec:cooperative}. The algorithm updates its multipliers using the actually payment after credit compensation, so unused credit does not enter the feedback as an additional spending allowance. Other buyers may continue adapting throughout the run; the constraint analysis does not require the joint bidding dynamics to converge.

\subsection{Generating and Updating Base Bids}
\label{subsec:online_coordinated}

Write $\theta_i=(\rho_i,\gamma_i)$ and
$\hat v_{i,t}=v_{i,t}/\gamma_i$, with $\hat\rho_i=\rho_i$ and
$\hat\gamma_i=\gamma_i$ throughout. Assume $\rho_i>0$,
$\gamma_i\ge1$, $0\le\hat v_{i,t}\le1$, and
$0\le g_{i,t}\le G$ for a known cap $G>0$.
For a relaxation $\nu_T\ge0$, the budget and ROI multipliers
$\mu_{i,t},\lambda_{i,t}\ge0$ determine the candidate bid
\begin{align}
 \overline b_{i,t}=
 \begin{cases}
 \dfrac{(1+\lambda_{i,t})\hat v_{i,t}+\lambda_{i,t}\nu_T}
 {\mu_{i,t}+\lambda_{i,t}},&\mu_{i,t}+\lambda_{i,t}>0,\\[3pt]
 G,&\mu_{i,t}+\lambda_{i,t}=0.
 \end{cases}
 \label{eq:online_individual_bid}
\end{align}
The second case defines the bid when both multipliers are zero.
At the start of block $m$, set $c_i^m=C_i^{m-1}$ and initialize the
remaining spendable credit to this balance. During the block,
$c_{i,t}^{\mathrm{rem}}$ tracks the credit still available.
With remaining cash budget $B_{i,t}$, the base bid is
\begin{align}
 b_{i,t}=\min\{\overline b_{i,t},B_{i,t}+c_{i,t}^{\mathrm{rem}},G\}
 \label{eq:coordinated_bid_cap}
\end{align}
The coordinator applies bid rotation to these base bids.

After the auction, let $q_{i,t}=x_{i,t}^{\mathrm C}g_{i,t}$
be the gross charge at the base-bid threshold. Redeem
$u_{i,t}=\min\{c_{i,t}^{\mathrm{rem}},q_{i,t}\}$ and collect
cash $p_{i,t}=q_{i,t}-u_{i,t}$. The updates use the actual cash payment:
\begin{align*}
 a_{i,t}&=p_{i,t}-\hat\rho_i,\\
 s_{i,t}&=x_{i,t}^{\mathrm C}(\hat v_{i,t}+\nu_T)-p_{i,t}.
\end{align*}
The budget signal measures cash spending relative to the budget rate.
The ROI signal measures relaxed normalized value minus cash payment.
With step sizes $\epsilon_B,\epsilon_R>0$, the multipliers are updated as
\begin{align}
 \mu_{i,t+1}&=\operatorname{Proj}_{[0,\overline\mu]}
       (\mu_{i,t}+\epsilon_Ba_{i,t}),
 \label{eq:coordinated_mu_update}\\
 \lambda_{i,t+1}&=\operatorname{Proj}_{[0,\overline\lambda]}
       (\lambda_{i,t}-\epsilon_Rs_{i,t}).
 \label{eq:coordinated_lambda_update}
\end{align}
The cash balance decreases by $p_{i,t}$ and spendable credit by
$u_{i,t}$. Newly earned credit becomes available in the next block.
Credit therefore affects bidding through both affordability and
pacing: available balances support current bids, and redeemed credit
reduces the cash payments used in subsequent multiplier updates.
The sharing rule operates on the resulting base bids.

\begin{algorithm}[t]
\caption{Coordinated bidding with adaptive pacing}
\label{alg:online_coordinated}
\begingroup\small
\begin{algorithmic}[1]
 \STATE Initialize $(\mu_{i,1},\lambda_{i,1},B_{i,1},C_i^0)
        \leftarrow(0,1,T\hat\rho_i,0)$ for every buyer $i$.
 \FOR{each block $m=1,\ldots,M$}
  \STATE Set $c_i^m\leftarrow C_i^{m-1}$ and
         $c_i^{\mathrm{rem}}\leftarrow c_i^m$ for every $i$.
  \FOR{each round $t\in\mathcal T_m$}
   \STATE Observe current values and form base bids using
          \eqref{eq:online_individual_bid}--\eqref{eq:coordinated_bid_cap}.
   \STATE Rotate bids and observe the outcome; set
          $q_{i,t}=x_{i,t}^{\mathrm C}g_{i,t}$ and compute
          $\phi_{i,t}$ by \eqref{eq:closed_form_shapley}.
   \STATE Redeem $u_{i,t}=\min\{c_i^{\mathrm{rem}},q_{i,t}\}$
          and collect $p_{i,t}=q_{i,t}-u_{i,t}$.
   \STATE Update the multipliers by
          \eqref{eq:coordinated_mu_update}--\eqref{eq:coordinated_lambda_update}.
   \STATE Set $B_{i,t+1}\leftarrow B_{i,t}-p_{i,t}$ and
          $c_i^{\mathrm{rem}}\leftarrow c_i^{\mathrm{rem}}-u_{i,t}$.
  \ENDFOR
  \STATE Set $C_i^m\leftarrow c_i^{\mathrm{rem}}
         +\sum_{t\in\mathcal T_m}\phi_{i,t}$ for every $i$.
 \ENDFOR
\end{algorithmic}
\endgroup
\end{algorithm}

\subsection{Budget and ROI Guarantees}

Let $P_i(T)$ and $V_i(T)$ denote buyer $i$'s cumulative cash payment
and advertiser value, respectively.

\begin{theorem}[Budget and ROI guarantees]
\label{thm:online_main}
Suppose $G$, $\gamma_i$, and $\rho_i$ are uniformly bounded. Set
$\epsilon_B=\epsilon_R=\nu_T=T^{-1/3}$ and use the projection
bounds in Lemma~\ref{lem:multipliers}.
For any partition of the horizon into $M$ blocks,
Algorithm~\ref{alg:online_coordinated} satisfies
\begin{align*}
 P_i(T)
 &\le T\hat\rho_i,\\
 [\hat\gamma_iP_i(T)-V_i(T)]_+
 &=O(T^{2/3}).
\end{align*}
Both bounds hold on every realized path.
The ROI bound does not imply exact finite-horizon ROI feasibility.
The constants are independent of the number of blocks and the
credit balances. No convergence or credit-stability assumption
is required.
\end{theorem}

\section{Experiments}
\label{sec:experiments}

We evaluate how bid coordination and savings allocation affect buyer value over repeated auctions. The experiments first compare the complete mechanism with independent bidding and simple bid rotation. We then compare the three credit-sharing rules under common pacing and
settlement settings, vary the assignment of budgets, and change when credit becomes available. These comparisons examine how the allocation of savings affects subsequent bidding, individual value, and coalition liquid welfare.

\subsection{Experimental Setup}
\label{sec:exp-design}

We consider eight buyers in repeated second-price auctions. Four form the coordinated coalition; the other four bid independently. The buyers
have different value distributions, budgets, and ROI targets, as specified in Appendix~\ref{app:experiments}.
Each comparison uses 100 matched markets with $T=100{,}000$ auctions; the baseline releases credit every $L=1{,}000$ auctions. Within a market, all methods use the same realized values and constraint parameters. All eight buyers update their pacing strategies separately under each method, so both internal and outside bids can
respond to the choice of sharing rule.

We compare the following five methods.
\begin{itemize}
    \item \emph{Independent Bidding (IB).} All internal buyers submit
    their base bids separately. The winner pays the highest competing
    bid, including bids from other internal buyers.

    \item \emph{Simple Rotation (SR).} Only the highest internal base
    bid is submitted. When the coalition wins, the winner pays the
    external threshold $d_t$ directly, retaining the payment saving
    immediately without a credit account.

    \item \emph{Winner Credit (WC).} Bid rotation is applied, and the
    entire payment saving $S_t$ is assigned to the winning buyer's
    credit account. This credit becomes available in the next block
    and reduces the cash needed for future payments.

    \item \emph{Equal Credit (EC).} Bid rotation is applied, and the
    payment saving is divided equally among all coalition buyers.
    Each buyer receives credit $S_t/n$, available in the next block.

    \item \emph{Shapley Credit (SC).} Bid rotation is applied, and the
    payment saving is allocated by the Shapley rule in
    \eqref{eq:closed_form_shapley}. Each buyer's credit reflects its
    contribution to the saving and becomes available in the next block.
\end{itemize}

We use the same bidding and payment rules for WC, EC, and SC. Buyers first use available credit to cover a payment and pay the remaining amount in cash. Credit earned in one block can be used from the next block onward, and bids are updated using the cash actually paid. The only difference is how the savings are shared among buyers. Comparing these methods therefore shows how sharing savings affects later bids and buyer value.

Separately, comparing SR with IB shows the effect of removing internal competition when the winner benefits immediately from the lower payment.

We report coalition value, individual value changes, credit shares, liquid welfare, and ROI violation. For market $s$, let $V_{i,s}$, $P_{i,s}$, and $B_{i,s}$ denote buyer $i$'s value, cash payment, and initial budget. We define coalition liquid welfare and ROI violation as
\begin{align*}
W_s=\sum_{i\in\mathcal N}\min\{B_{i,s},V_{i,s}/\hat\gamma_{i,s}\},
\qquad
E_s=\sum_{i\in\mathcal N}[P_{i,s}-V_{i,s}/\hat\gamma_{i,s}]_+.
\end{align*}
The ROI violation $E_s$ is measured in cash units. Budget percentages are computed by summing the numerator and the initial budgets across markets before taking the ratio. Confidence intervals are computed by resampling entire matched markets. Appendix~\ref{app:experiments} gives the parameter settings, further statistical details, and complete results for all 16 configurations.

\subsection{Contribution of Bid Rotation}
\label{sec:rotation_ablation}

Table~\ref{tab:controlled_ablation} shows the aggregate outcomes in the
baseline. SC raises mean coalition value by $7.611\%$ over IB, while SR raises it by $7.323\%$.
Simple rotation therefore captures most of the aggregate gain. To
understand the role of contribution-based sharing, we also examine how
savings and subsequent value are distributed across buyers.

\begin{table}[ht]
\centering
\caption{Experimental Results}
\label{tab:controlled_ablation}
\small
\setlength{\tabcolsep}{3.5pt}
\adjustbox{max width=\columnwidth}{%
\begin{tabular}{lcrr}
\toprule
Method & $W/B$ (\%) & \makecell{$E/B$ (\%)} & \makecell{ROI violation /\\budget} \\
\midrule
IB & \est{242.790}{[240.968,244.658]} & 97.936 & 1.735 \\
SR & \est{260.569}{[258.507,262.655]} & 99.705 & 0.293 \\
WC & \est{260.453}{[258.396,262.531]} & 99.688 & 0.311 \\
EC & \est{259.796}{[257.738,261.880]} & 99.169 & 0.802 \\
SC & \est{261.270}{[259.200,263.353]} & 99.378 & 0.617 \\
\bottomrule
\end{tabular}}
\end{table}

In the baseline, every coalition buyer obtains more value under SC
than IB in every sampled market. Nonnegative individual changes relative
to IB also hold in all sampled markets of the other 14 configurations
with credit release inside the horizon. These results describe the
complete mechanism in the tested environments. The following ablation
holds rotation and credit settlement fixed to examine the sharing rule.

\subsection{Effect of Credit Allocation}
\label{sec:sharing_ablation}

\begin{figure*}[t]
\centering
\includegraphics[width=\textwidth]{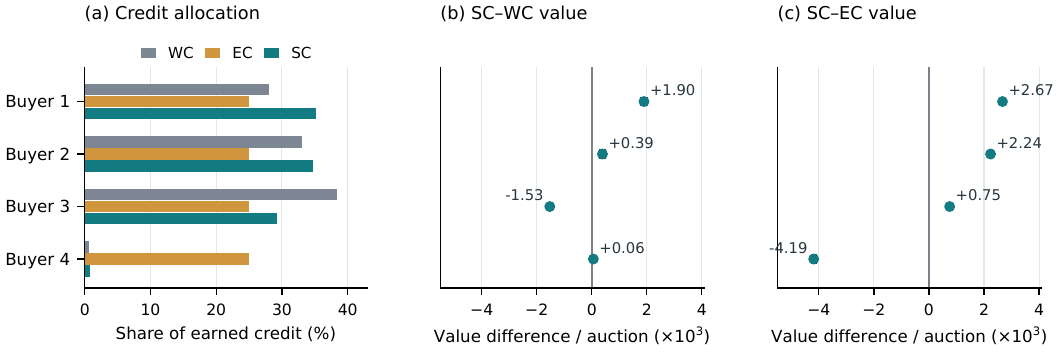}
\caption{Ablation of Saving-sharing Rules.}
\Description{Three panels compare earned-credit shares under winner, equal, and Shapley credit, and the four buyers' value differences under SC versus WC and EC. SC shifts credit from Buyer 3 to the other coalition buyers relative to WC; the value differences include both gains and losses.}
\label{fig:sharing_ablation}
\end{figure*}

\paragraph{From winners to contributors.}
Figure~\ref{fig:sharing_ablation} compares credit allocation and buyer
value under WC, EC, and SC. WC gives all credit to the current winner.
Under SC, $55.539\%$ of total credit goes to buyers that contribute
to the saving without winning the auction. This is consistent with
the contribution bounds in Section~\ref{subsec:contribution_fairness}:
the winner receives at most half of each positive saving, leaving at
least half for nonwinning contributors. In the baseline, $99.997\%$ of SC credit released before the end of
the horizon is redeemed. The allocated savings therefore enter cash
settlement and the feedback used to update later bids.

The change in credit allocation is accompanied by changes in buyer value. Buyer~3's
credit share falls from $38.443\%$ under WC to $29.300\%$ under SC,
while the other three shares rise. Relative to WC, Buyers~1, 2, and 4
gain $2.092\%$, $0.427\%$, and $6.429\%$ in mean value, and Buyer~3
receives $1.958\%$ less. Buyer~3 wins $2.138\%$ fewer auctions, whose
mean value is $0.184\%$ higher: its value change primarily reflects
fewer acquired impressions. The exact wins/value decomposition is
given in Appendix~\ref{app:advertiser_outcomes}.

Overall, SC increases coalition value by $0.314\%$ relative to WC
(95\% CI $[0.301\%,0.327\%]$). In every sampled market,
this aggregate gain accompanies a value reduction exceeding $1\%$
for at least one buyer. Sharing savings among their contributors thus
changes the distribution of subsequent auction opportunities; an aggregate gain does not imply that every buyer gains relative to WC.

\paragraph{Contribution sharing versus equal sharing.}
EC removes the dependence of credit on contribution: every buyer receives one quarter of each saving. In the baseline, $31.724\%$ of EC credit is assigned to recipients whose capped contribution is zero in the corresponding auction. By construction, SC assigns zero credit
to zero-contribution buyers on any given bid profile. In its realized trajectory, Buyer~4 receives only $0.835\%$ of total credit across the horizon,
compared with EC's $25\%$. Buyers~1--3 obtain a higher mean value under
SC than EC, while Buyer~4 obtains $81.473\%$ less. Coalition value increases by $0.567\%$ (95\% CI $[0.547\%,0.591\%]$).
The large individual difference motivates the budget-assignment
ablation below: equal credit can have a particularly strong effect when the recipient has very little cash of its own.

\subsection{Role of Budget Heterogeneity}
\label{sec:budget_assignment_ablation}

Buyer~4 has the smallest budget in the original profiles. Its EC credit amounts to $549.661\%$ of its initial budget, compared with $18.321\%$ under SC. To determine whether the large value difference is specific to this buyer's value distribution, we cyclically reassign the four sampled budgets while keeping value distributions, ROI targets, outside-buyer parameters, and the total coalition budget unchanged.

\begin{table}[t]
\centering
\caption{Budget Ablation Results}
\label{tab:budget_assignment}
\small
\setlength{\tabcolsep}{3.5pt}
\begin{tabular}{lcrr}
\toprule
Assignment & \makecell{Small-budget\\buyer} & \makecell{That buyer's\\value} & \makecell{Coalition\\value} \\
\midrule
Original & 4 & $-81.473$ & $+0.567$ \\
Shift 1 & 3 & $-75.881$ & $+0.533$ \\
Shift 2 & 2 & $-79.140$ & $+0.022$ \\
Shift 3 & 1 & $-81.236$ & $-0.281$ \\
\bottomrule
\end{tabular}
\end{table}

Table~\ref{tab:budget_assignment} shows that EC's large value advantage moves with the small-budget position across all four value profiles. In a second ablation, we give each buyer one quarter of the same total budget. The four SC--EC mean value changes then range from $-2.052\%$ to $+1.770\%$. Removing budget heterogeneity eliminates the extreme individual gap, while smaller distributive differences remain.

The two rules distribute purchasing power differently. Equal sharing can give a buyer substantial credit relative to a small cash budget, while contribution sharing ties credit to the savings that buyer helps create. EC also produces higher coalition value in the last budget permutation. Contribution fairness therefore does not by itself imply the highest subsequent aggregate value.

\subsection{Credit Availability and Efficiency}
\label{sec:credit_availability_ablation}

\paragraph{Removing credit use within the horizon.}
We set $L=T$ and start from zero credit, so all newly assigned credit becomes available only after the evaluation horizon. WC, EC, and SC then produce identical bids, allocations, cash payments, and advertiser values, including the outcomes of the four outside bidders. The credit allocations differ, but these balances cannot support bids within the horizon. The same agreement holds during the first block of the baseline. This control shows that credit availability is the channel through which the sharing rule affects subsequent bids and buyer value.

\begin{figure}[t]
\centering
\includegraphics[width=\columnwidth]{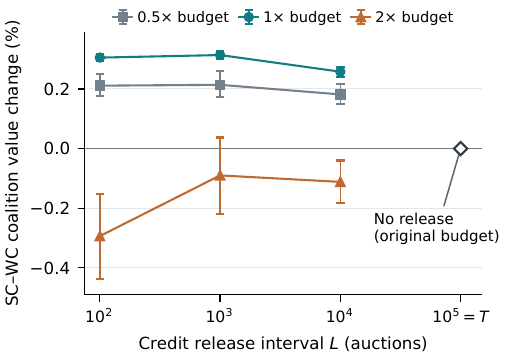}
\caption{SC--WC coalition-value changes as credit release is delayed,
with pointwise 95\% intervals.}
\Description{Coalition-value changes under SC relative to WC for release intervals of 100, 1000, and 10000 auctions, at half, original, and double budgets, with 95 percent confidence intervals. Gains are positive at half and original budgets; the double-budget estimates are negative.}
\label{fig:release_ablation}
\end{figure}

\paragraph{Budget scale and release delay.}
Figure~\ref{fig:release_ablation} varies the release interval while holding the horizon fixed, at half, original, and double internal budgets. SC's coalition-value advantage over WC is positive for the half and original budgets at all three release intervals. With double budgets it becomes $-0.294\%$, $-0.090\%$, and $-0.112\%$ for $L=100$, $1{,}000$, and $10{,}000$, respectively. Credit allocation therefore changes who can fund future bids, but the aggregate consequence depends on budget scale and how soon the credit can be used.

Liquid welfare and ROI violation provide another view of these
outcomes (Table~\ref{tab:controlled_ablation}). Baseline SC has a higher raw value than WC but $0.311$ percentage points lower liquid welfare as a fraction of budget (95\% CI $[-0.379,-0.244]$). Its normalized ROI violation is $0.617\%$ of budget, compared with WC's $0.311\%$.
Buyers~1, 2, and 4 reach their liquid-welfare caps under both rules in every baseline market, so the liquid-welfare difference comes entirely from Buyer~3. Likewise, EC's extra value for Buyer~4 does not raise that buyer's already saturated liquid welfare. The additional credit is redeemed, and EC gives this buyer more raw value; the capped metric records a different aspect of the outcome.

The accounting inequality in Appendix~\ref{app:experiments} connects
the baseline results to liquid welfare. Under SC, unused cash is
$0.0056\%$ and normalized ROI violation is $0.6172\%$ of the pooled
coalition budget. Their complement gives a welfare certificate of
$99.3772\%$ of that budget, compared with observed liquid welfare of
$99.3777\%$. Appendix~\ref{app:experiments} reports these terms and
their uncertainty for all five methods. This calculation uses recorded
payments and values and does not require solving the allocation benchmark.

Additional traffic and ROI-target variations are reported in
Appendix~\ref{app:complete_ablations}. Under higher ROI targets, SC
improves coalition value by $0.737\%$ over WC but is $0.336\%$ below EC.
Under the traffic shift, its SC--WC value interval includes zero.
The efficiency effects of contribution sharing therefore depend on
the market conditions, even though its allocation properties hold for
every fixed base-bid profile.

\subsection{Online A/B Test}
\label{sec:exp-ab-test}

We evaluate the complete SC mechanism in a 17-day
account-level A/B test.
Advertiser accounts are randomly assigned to a control
group using independent bidding or a treatment group
using SC.
Each group contains approximately $2.5\times10^8$
auction samples. The increase in advertiser value is $2.2\%$ (95\% CI $[0.93\%,3.47\%]$, $p<10^{-3}$).
The estimated change in platform revenue is $+0.335\%$
(95\% CI $[-0.05\%,0.72\%]$, $p=0.087$),
which is not statistically significant.

This experiment measures the deployment effect of
the complete mechanism relative to independent bidding.
The controlled ablation separately examines the
effect of the sharing rule.
Because auction competition and pacing can connect
accounts across treatment groups, the deployment
estimate should be interpreted in the context of
the experiment's market exposure and account isolation.

\section{Conclusion}
We developed a coordinated auto-bidding mechanism for buyers with separate budgets and ROI constraints. The mechanism combines bid rotation to reduce internal competitions, Shapley-value sharing to distribute the savings according to contribution, and delayed credit accounts to support future bidding. Delaying credit availability separates current savings allocation from its use in subsequent bid updates. An adaptive pacing algorithm incorporates
available credit into bidding decisions, with theoretical results on budget control and cumulative ROI violation.

Synthetic experiments show that the complete mechanism improves
mean coalition value relative to independent bidding, with most
of the aggregate gain coming from removing internal competition. The matched ablation further shows that the sharing rule affects how value is distributed across buyers and the resulting ROI shortfalls. A 17-day account-level A/B test estimates a $2.2\%$ increase in advertiser value under the tested deployment. Together, the mechanism and analysis connect the allocation of coordination savings with their use in repeated bidding, while distinguishing contribution-based fairness from the value buyers obtain.
\bibliographystyle{ecta}
\bibliography{sample-bibliography.bib}

% Compact replacement theory appendix; full derivations are preserved in
% revision_notes/expanded_appendix/appendix_theory_full.tex (not compiled).

\section{Proofs for the Cooperative Mechanism}
\label{app:cooperative}

\paragraph{Rotation and price layers.}
If the highest internal base bid is at most $d_t$, the external bidder
wins before and after rotation. Otherwise the same highest internal
buyer wins, and its payment falls from $\max\{d_t,b_{(2),t}\}$ to $d_t$.
This proves Lemma~\ref{lemma:bid_rotation}, including the prescribed ties.
For $K_t\ge2$, define
\[
 A_{\ell,t}=\{k_1,\ldots,k_\ell\},\qquad
 \Delta_{\ell,t}=b_{k_\ell,t}-b_{k_{\ell+1},t}\ge0.
\]
A coalition not containing both $k_1,k_2$ leaves the second-highest bid
in place. Otherwise, if $r$ is the first excluded rank (or $K_t+1$ when
none is excluded), its saving is
$b_{k_2,t}-b_{k_r,t}=\sum_{\ell=2}^{r-1}\Delta_{\ell,t}$.
This proves~\eqref{eq:saved-game}. Tied bids contribute zero-size layers;
when $K_t<2$, the saving is zero.

\paragraph{Shapley formula and computation.}
The general formula is
\begin{align*}
 \phi_{i,t}={}&\sum_{\mathcal C\subseteq\mathcal N\setminus\{i\}}
 \frac{|\mathcal C|!(n-|\mathcal C|-1)!}{n!}\\
 &\qquad\cdot\bigl(\widetilde v_t(\mathcal C\cup\{i\})
                   -\widetilde v_t(\mathcal C)\bigr).
\end{align*}
For the unanimity game $w_A(\mathcal C)=\mathbf1\{A\subseteq\mathcal C\}$,
a member of $A$ contributes one exactly when it is last among $A$ in a
uniformly random permutation; its Shapley value is $1/|A|$. All other
buyers are null players. Since
$\widetilde v_t=\sum_{\ell=2}^{K_t}\Delta_{\ell,t}w_{A_{\ell,t}}$,
linearity proves~\eqref{eq:closed_form_shapley}. Every layer is distributed
once, so $\sum_i\phi_{i,t}=\sum_{\ell=2}^{K_t}\Delta_{\ell,t}=S_t$,
proving Theorem~\ref{thm:shapley_value}. If $K_t<2$, return zero credits.
Otherwise, sort the bids and scan ranks $K_t,\ldots,2$, maintaining the suffix sum
$z\leftarrow z+\Delta_{\ell,t}/\ell$ and setting $\phi_{k_\ell,t}=z$.
Finally set $\phi_{k_1,t}=z$ and all remaining credits to zero. This takes
$O(n\log n)$ time.

\paragraph{Contribution fairness and the core.}
Removing $k_r$ destroys exactly the layers with
$\ell\ge a_r:=\max\{2,r\}$. Thus
$e_{k_r,t}=\sum_{\ell=a_r}^{K_t}\Delta_{\ell,t}$, which is the stated
capped contribution and grand-coalition marginal contribution. For ranks
$r\le s$, both $e_{k_r,t}-e_{k_s,t}$ and
$\phi_{k_r,t}-\phi_{k_s,t}$ sum the layers $a_r\le\ell<a_s$; the latter
weights them by $1/\ell\in[1/K_t,1/2]$. Taking $a_s=K_t+1$ also covers a
buyer outside $\mathcal K_t$. Equal contributions have only zero-size
intervening layers and hence equal credits. These observations prove
both bounds in Proposition~\ref{prop:contribution_fairness}; the cases
$K_t<2$ and two null buyers are immediate. Moreover,
\[
 \sum_{i\in\mathcal C}\phi_{i,t}
 =\sum_{\ell=2}^{K_t}\Delta_{\ell,t}
      \frac{|\mathcal C\cap A_{\ell,t}|}{\ell}
 \ge\sum_{\ell=2}^{K_t}\Delta_{\ell,t}
      \mathbf1\{A_{\ell,t}\subseteq\mathcal C\}.
\]
The right side is $\widetilde v_t(\mathcal C)$, and equality holds for the
grand coalition, proving Theorem~\ref{thm:core}. Shapley linearity and
summation of these inequalities prove Corollary~\ref{cor:block_core}.

\paragraph{Credit conservation.}
Rotation and efficiency give\newline
$\sum_iq_{i,t}=\sum_ix_{i,t}^{\mathrm C}d_t+\sum_i\phi_{i,t}$, including
rounds with no internal winner. Because only starting credit can be
used within a block,\newline
$\sum_{t\in\mathcal T_m}u_{i,t}
=\min\{c_i^m,Q_i^m\}=R_i^m$. Therefore
$P_i^m=Q_i^m-R_i^m$ and
$C_i^m=C_i^{m-1}-R_i^m+\Phi_i^m$.
Telescoping from $C_i^0=0$ proves
$R_i^{1:M}+C_i^M=\sum_t\phi_{i,t}$; summing the core inequalities gives
\eqref{eq:credit_entitlement_core}. For any round prefix, let $O_i(s)$
include all outstanding credit, both spendable and newly earned.
Since $O_i(t)-O_i(t-1)=\phi_{i,t}-u_{i,t}$,
\[
 \sum_{t\le s}\sum_i p_{i,t}
 =\sum_{t\le s}\sum_i x_{i,t}^{\mathrm C}d_t+\sum_iO_i(s).
\]
Block boundaries change availability but not this total; at block end,
$O_i(s)=C_i^m$. This proves Corollary~\ref{cor:credit_entitlements}.
All coalition comparisons hold the realized base-bid path fixed.

\section{Proof of the Budget and ROI Guarantees}
\label{app:individual}

Throughout this proof, hats and unhatted symbols denote the same
specified parameters: $\hat\rho_i=\rho_i$ and $\hat\gamma_i=\gamma_i$.
Fix a buyer and suppress its index. Set $x_t=x_{i,t}^{\mathrm C}$,
$\epsilon_B=\epsilon_R=\epsilon$, $\nu=\nu_T$, and
\[
 a_t=p_t-\rho,\qquad r_t=p_t-x_t(\hat v_t+\nu)=-s_{i,t}.
\]
Define the deterministic constants
\begin{align}
 A&=(G+\rho)^2+(G+1+\nu)^2,\nonumber\\
 H_T&=\sqrt{1+2\epsilon T+\epsilon^2AT}.
 \label{eq:appendix_joint_cap}
\end{align}

\begin{lemma}[Multiplier bounds]
\label{lem:multipliers}
Use $\overline\mu,\overline\lambda\ge H_T$. On every realized path,
\[
 \mu_t^2+\lambda_t^2\le1+(t-1)(2\epsilon+\epsilon^2A)
 \quad(1\le t\le T+1),
\]
and neither upper projection truncates an update.
\end{lemma}
\begin{proof}
Let $h_t=(1+\lambda_t)\hat v_t+\lambda_t\nu-(\mu_t+\lambda_t)g_t$.
A win implies $g_t\le b_t\le\overline b_t$, so $x_th_t\ge0$, even
with affordability clipping. When both multipliers vanish, the same
inequality follows from $h_t=\hat v_t\ge0$. As $p_t=x_tg_t-u_t$,
\begin{align*}
 D_t:=\mu_ta_t+\lambda_tr_t
 &=x_t\hat v_t-x_th_t-(\mu_t+\lambda_t)u_t-\mu_t\rho\le1.
\end{align*}
Also $0\le p_t\le G$ implies $a_t^2+r_t^2\le A$. Projection onto the
nonnegative orthant gives a provisional next vector $w_t$ satisfying
\[
 \|w_t\|^2\le\mu_t^2+\lambda_t^2+2\epsilon D_t+\epsilon^2A.
\]
Starting from $(\mu_1,\lambda_1)=(0,1)$, induction bounds this by
$1+t(2\epsilon+\epsilon^2A)\le H_T^2$. Thus neither coordinate exceeds
the upper cap, completing the induction.
\end{proof}

\paragraph{Cash-budget control.}
On a win, $g_t\le B_t+c_t^{\mathrm{rem}}$, so
$p_t=(g_t-c_t^{\mathrm{rem}})_+\le B_t$; on a loss, $p_t=0$.
Starting from $B_1=T\rho$, the cash balance therefore remains
nonnegative and $P(T)\le T\rho$ on every realized path.

\paragraph{ROI violation.}
Because the upper projection does not bind,
$\lambda_{t+1}\ge\lambda_t+\epsilon r_t$. Summing and using
$\lambda_1=1$ and $\lambda_{T+1}\le H_T$ gives
\[
 \sum_{t=1}^T r_t\le(H_T-1)/\epsilon.
\]
Since $r_t=p_t-x_t(\hat v_t+\nu)$ and $0\le x_t\le1$,
\begin{align}
 [\gamma P(T)-V(T)]_+
 &\le\gamma\left((H_T-1)/\epsilon+\nu T\right).
 \label{eq:appendix_roi_current}
\end{align}
With $\epsilon=\nu=T^{-1/3}$ and the theorem's boundedness assumptions,
$A=O(1)$ and $H_T=O(T^{1/3})$, so the right side is $O(T^{2/3})$.
This proves Theorem~\ref{thm:online_main}. Both bounds are pathwise,
and their constants involve neither block count nor credit balances;
no convergence or credit-stability assumption is used.

% Compact submission module. Expanded evidence remains in
% revision_notes/expanded_appendix and the supplied experimental archive.
\section{Experimental Details and Additional Results}
\label{app:experiments}
\providecommand{\apxci}[3]{\ensuremath{#1\,[#2,#3]}}

\paragraph{Markets and implementation.}
Table~\ref{tab:exp-main-profile} gives the eight profiles; buyers 1--4
coordinate. Values are independent across buyers and rounds, with
$\mathrm{Beta}_{[\ell,u]}(a,b)$ denoting an affine-scaled Beta law.
Budget rates and ROI targets are independently uniform on the listed
ranges, sampled once per market; $B_i=T\hat\rho_i$.
The original suite uses 100 seeds (2026102601--2026102700),
$T=100{,}000$, $G=1$, $L=1{,}000$, and
$\epsilon_B=\epsilon_R=\nu_T=T^{-1/3}$ unless varied.
Initialize $\mu=0$, $\lambda=1$, and zero credit; project multipliers
onto $[0,10^9]$ (upper projections never bind).
All methods share realized inputs, but all eight bidders adapt
separately in each method. IB, SR and outsiders stop and freeze below
$G$ cash; credit methods cap bids by cash plus available credit and
use actual-cash feedback. Thus SR is not merely zero-delay WC.
New credit is usable next block and does not expire. Outside bidders
win cross-group ties; within-group ties favor the smallest index.
The $8.7\%$ estimate retained in the abstract concerns an earlier
controller with a positive ROI-multiplier floor, not this current
baseline; its historical summaries are kept separate from these runs.

\begin{table}[t]
\centering
\caption{Profiles: scaled-Beta parameters and uniform constraint ranges.}
\label{tab:exp-main-profile}
\small\setlength{\tabcolsep}{3pt}
\begin{tabular}{@{}ccrr@{}}
\toprule
Buyer & $(a,b;\ell,u)$ & $\hat\rho_i$ & $\hat\gamma_i$\\
\midrule
1 & $(6,2;.07,.68)$ & $[.04,.055]$ & $[1.05,1.15]$\\
2 & $(5.2,2.2;.06,.64)$ & $[.045,.060]$ & $[1.10,1.22]$\\
3 & $(3.4,3;.05,.57)$ & $[.05,.07]$ & $[1.20,1.35]$\\
4 & $(2,5;.12,.72)$ & $[.0006,.0009]$ & $[1.02,1.12]$\\
5 & $(2.8,4.2;.05,.80)$ & $[.045,.07]$ & $[1.25,1.45]$\\
6 & $(2.4,4.6;.04,.70)$ & $[.055,.085]$ & $[1.15,1.25]$\\
7 & $(2,5;.03,.63)$ & $[.04,.065]$ & $[1.10,1.20]$\\
8 & $(2.2,5;.03,.65)$ & $[.05,.08]$ & $[1.10,1.20]$\\
\bottomrule
\end{tabular}
\end{table}

\paragraph{Metrics and inference.}
For market $s$, value $V_{i,s}$ and actual cash $P_{i,s}$ define
\begin{equation}
 W_s=\sum_{i\in\mathcal N}\min\{B_{i,s},V_{i,s}/\hat\gamma_{i,s}\}.
 \label{eq:coalition_liquid_welfare}
\end{equation}
Set $E_s=\sum_i[P_{i,s}-V_{i,s}/\hat\gamma_{i,s}]_+$,
$U_s=\sum_i(B_{i,s}-P_{i,s})$, and $K_s=B_s-U_s-E_s\le W_s$,
where $B_s=\sum_iB_{i,s}$. Indeed, $P_{i,s}\le B_{i,s}$ implies
$P_{i,s}-[P_{i,s}-V_{i,s}/\hat\gamma_{i,s}]_+
=\min\{P_{i,s},V_{i,s}/\hat\gamma_{i,s}\}\le
\min\{B_{i,s},V_{i,s}/\hat\gamma_{i,s}\}$.
Budget-normalized metrics pool numerators and budgets across markets;
relative effects are ratios of pooled differences to comparator totals,
not means of market percentages. Main Table~\ref{tab:controlled_ablation}
uses $10^3V/T$ and budget percentages. Table~\ref{tab:appendix_constraint_metrics}
gives the baseline accounting terms; the certificate is not an optimized
benchmark. Intervals use 10,000 paired whole-market bootstrap resamples
(seed 20261026), preserving all buyers and methods. They are pointwise
95\% percentile intervals, without adjustment across configurations;
the four baseline SC--WC absolute-value bands instead use a centered
maximum-standardized critical value of $2.444822$.

Credit shares use each method's own earned-credit total. Redemption
rates exclude final-block pending credit from the denominator. With
zero initial credit, managed cash satisfies
$P_{\mathcal N}=Q_{\mathcal N}^{\rm auc}+C^{\rm end}$;
seller receipts are $Q_{\mathcal N}^{\rm auc}+P_{\rm out}$,
excluding outstanding credit liabilities. Terminal credit is not value;
no operating costs or fees are modeled.

\paragraph{Advertiser outcomes.}
\label{app:advertiser_outcomes}
Write $V=N\bar v$ for wins and mean won value. The exact decomposition is
$\Delta V=\tfrac12(\bar v^{\rm SC}+\bar v^{\rm WC})\Delta N+
\tfrac12(N^{\rm SC}+N^{\rm WC})\Delta\bar v$.
For Buyer~3, the market average is\newline
$-1.525463=-1.666213+0.140750$ in $10^3V/T$ units;
pooled wins fall $2.137944\%$ while mean won value rises $0.183802\%$.
This accounts for jointly evolving trajectories, not separate causal
changes with opponents held fixed. Fixed-profile contribution fairness
does not imply universal advertiser-value gains.

\paragraph{All controlled configurations.}
\label{app:complete_ablations}
Table~\ref{tab:appendix_all_ablations} retains all 16 supplied configurations,
fixed before production runs following a separate, unpooled 30-market pilot.
Budget scaling changes internal budgets only. Shift $r$ sets
$B_i^{(r)}=B_{1+((i+r-1)\bmod4)}$; equal budgets allocate one quarter
of total cash to each member. Values and targets stay with their buyers.
The traffic shift multiplies internal/outside values by $.75/1.15$
from round 50,001; higher ROI multiplies internal targets by $1.5$.
With $L=T$, WC/EC/SC have identical physical outcomes and zero redemption,
although pending-credit ownership differs. None of these comparisons
fixes outside bids.

\begin{table*}[t]
\centering
\caption{All 16 controlled configurations (100 matched markets each).
Value changes are percentages; welfare/violation differences are percentage
points of pooled budget. Brackets are pointwise paired 95\% intervals.}
\label{tab:appendix_all_ablations}
\small\setlength{\tabcolsep}{5pt}
\begin{tabular}{@{}lrr@{}}
\toprule
Configuration & Value SC--WC & Value SC--EC\\
\midrule
$0.5\times B$, $L=100$ & \apxci{+0.211}{+0.178}{+0.251} & \apxci{+0.699}{+0.669}{+0.728} \\
$0.5\times B$, $L=1{,}000$ & \apxci{+0.214}{+0.172}{+0.259} & \apxci{+0.830}{+0.795}{+0.865} \\
$0.5\times B$, $L=10{,}000$ & \apxci{+0.182}{+0.149}{+0.216} & \apxci{+0.724}{+0.689}{+0.764} \\
$1\times B$, $L=100$ & \apxci{+0.305}{+0.293}{+0.317} & \apxci{+0.550}{+0.530}{+0.573} \\
$1\times B$, $L=1{,}000$ (base) & \apxci{+0.314}{+0.301}{+0.327} & \apxci{+0.567}{+0.547}{+0.591} \\
$1\times B$, $L=10{,}000$ & \apxci{+0.258}{+0.240}{+0.275} & \apxci{+0.187}{+0.164}{+0.211} \\
$2\times B$, $L=100$ & \apxci{-0.294}{-0.437}{-0.153} & \apxci{+0.530}{+0.473}{+0.587} \\
$2\times B$, $L=1{,}000$ & \apxci{-0.090}{-0.219}{+0.037} & \apxci{+0.312}{+0.256}{+0.369} \\
$2\times B$, $L=10{,}000$ & \apxci{-0.112}{-0.182}{-0.040} & \apxci{-1.109}{-1.187}{-1.034} \\
\midrule
Traffic shift & \apxci{+0.026}{-0.029}{+0.076} & \apxci{+0.448}{+0.417}{+0.480} \\
Higher ROI targets & \apxci{+0.737}{+0.703}{+0.770} & \apxci{-0.336}{-0.381}{-0.290} \\
No release: $L=T$ & \apxci{0.000}{0.000}{0.000} & \apxci{0.000}{0.000}{0.000} \\
Equal budgets & \apxci{+0.343}{+0.339}{+0.347} & \apxci{+0.289}{+0.287}{+0.291} \\
Budget shift 1 & \apxci{+0.272}{+0.262}{+0.281} & \apxci{+0.533}{+0.522}{+0.544} \\
Budget shift 2 & \apxci{+0.320}{+0.308}{+0.333} & \apxci{+0.022}{+0.007}{+0.037} \\
Budget shift 3 & \apxci{+0.312}{+0.302}{+0.321} & \apxci{-0.281}{-0.299}{-0.263} \\
\bottomrule
\end{tabular}
\par\medskip
\begin{tabular}{@{}lrr@{}}
\toprule
Configuration & SC--WC $\Delta(W/B)$ & SC--WC $\Delta(E/B)$\\
\midrule
$0.5\times B$, $L=100$ & \apxci{-0.0005}{-0.0025}{+0.0018} & \apxci{+0.0005}{-0.0018}{+0.0024} \\
$0.5\times B$, $L=1{,}000$ & \apxci{0.0000}{-0.0024}{+0.0024} & \apxci{0.0000}{-0.0024}{+0.0024} \\
$0.5\times B$, $L=10{,}000$ & \apxci{+0.0034}{+0.0010}{+0.0058} & \apxci{-0.0033}{-0.0058}{-0.0010} \\
$1\times B$, $L=100$ & \apxci{-0.3148}{-0.3853}{-0.2462} & \apxci{+0.3116}{+0.2441}{+0.3813} \\
$1\times B$, $L=1{,}000$ (base) & \apxci{-0.3108}{-0.3786}{-0.2443} & \apxci{+0.3057}{+0.2410}{+0.3725} \\
$1\times B$, $L=10{,}000$ & \apxci{-0.2977}{-0.3534}{-0.2430} & \apxci{+0.2350}{+0.1921}{+0.2786} \\
$2\times B$, $L=100$ & \apxci{-0.7070}{-0.9717}{-0.4516} & \apxci{-0.0135}{-0.0236}{-0.0032} \\
$2\times B$, $L=1{,}000$ & \apxci{-0.3847}{-0.6165}{-0.1581} & \apxci{+0.0023}{-0.0046}{+0.0091} \\
$2\times B$, $L=10{,}000$ & \apxci{-0.3610}{-0.4862}{-0.2372} & \apxci{+0.0010}{-0.0044}{+0.0063} \\
\midrule
Traffic shift & \apxci{-0.5405}{-0.6074}{-0.4784} & \apxci{+0.2172}{+0.1809}{+0.2517} \\
Higher ROI targets & \apxci{+0.8008}{+0.7641}{+0.8364} & \apxci{+0.0043}{-0.0257}{+0.0359} \\
No release: $L=T$ & \apxci{0.0000}{0.0000}{0.0000} & \apxci{0.0000}{0.0000}{0.0000} \\
Equal budgets & \apxci{-0.0230}{-0.0391}{-0.0093} & \apxci{+0.0230}{+0.0093}{+0.0391} \\
Budget shift 1 & \apxci{+0.0026}{+0.0017}{+0.0036} & \apxci{-0.0025}{-0.0035}{-0.0016} \\
Budget shift 2 & \apxci{-0.0206}{-0.0315}{-0.0111} & \apxci{+0.0205}{+0.0111}{+0.0315} \\
Budget shift 3 & \apxci{-0.0210}{-0.0320}{-0.0109} & \apxci{+0.0210}{+0.0109}{+0.0320} \\
\bottomrule
\end{tabular}
\caption{Baseline constraint-aware outcomes: percentages of pooled initial
budget, with pointwise 95\% whole-market intervals; $K/B$ is a point estimate.}
\label{tab:appendix_constraint_metrics}
\small\setlength{\tabcolsep}{5pt}
\begin{tabular}{@{}lrrrr@{}}
\toprule
Method & $W/B$ & $E/B$ & $U/B$ & $K/B$\\
\midrule
IB & \apxci{97.9363}{97.5294}{98.3092} & \apxci{1.7354}{1.4913}{1.9794} & \apxci{0.3407}{0.1412}{0.5822} & $97.9239$ \\
SR & \apxci{99.7055}{99.5865}{99.8141} & \apxci{0.2925}{0.1842}{0.4113} & \apxci{0.0209}{0.0206}{0.0213} & $99.6866$ \\
WC & \apxci{99.6885}{99.5668}{99.7999} & \apxci{0.3114}{0.2000}{0.4331} & \apxci{0.0007}{0.0006}{0.0007} & $99.6879$ \\
EC & \apxci{99.1686}{98.9550}{99.3697} & \apxci{0.8024}{0.6175}{0.9969} & \apxci{0.0295}{0.0040}{0.0727} & $99.1681$ \\
SC & \apxci{99.3777}{99.2026}{99.5423} & \apxci{0.6172}{0.4542}{0.7883} & \apxci{0.0056}{0.0006}{0.0157} & $99.3772$ \\
\bottomrule
\end{tabular}
\end{table*}

\paragraph{External baselines and independent confirmation.}
\label{app:external_baselines}
HP adapts the two-budget-multiplier internal-selection/external-bid
structure of \citet{chen2023coordinated}, sharing an ROI multiplier
updated from actual coordinated cash outcomes. HVC selects the funded
member with greatest raw value, then uses its common budget--ROI bid
\cite{guan2025coordination}; HVCN selects normalized value instead.
These methods pay the outside price immediately, have no credit, and
freeze below $G$ cash. The budget/ROI adaptations do not inherit the
source papers' guarantees.

Separate validation uses 20 markets per environment (baseline, equal
budgets, higher ROI), seeds 2026111001--2026111020. Each method selects
one pair from $\epsilon_B\in\{.1T^{-1/2},.1T^{-1/3},T^{-1/3},10T^{-1/3}\}$
and $\epsilon_R\in\{.1T^{-1/3},T^{-1/3},10T^{-1/3}\}$; outside rates
and $\nu_T$ remain fixed. Selection maximizes equal-environment mean
value subject to pooled $E/B\le1\%$ in every environment; if none
qualifies, minimize worst-environment violation first. IB uses this
fallback. Exact ties follow grid order. Selected $\epsilon_R=10T^{-1/3}$
for all eight methods; $\epsilon_B=T^{-1/3}$ except IB/HVC, which use
$.1T^{-1/3}$. The grid boundary and tolerance are not optimal tuning
or exact feasibility.

Confirmation uses 100 new matched markets per environment (seeds
2026112001--2026112100), never pooled with the original suite.
Common-rate WC/EC/SC comparisons isolate sharing rules; independently selected
rates examine parameter sensitivity. Table~\ref{tab:hp_confirmation_effects}
shows SC--HP value effects. Selected baseline SC/HP value is
$259.671/259.125$ ($10^3V/T$), but $E/B$ is $.334/.142\%$ and
$W/B$ is $99.428/99.755\%$. Selected HVC value is $205.141$;
Buyer~3 loses $2.186\%$ under SC versus HP.
With higher ROI, selected SC--EC is $-.915\%$
($[-.968,-.862]\%$), despite lower violation ($.662/.956\%$).

\begin{table}[t]
\centering
\caption{Independent-confirmation SC--HP value change (\%), with
pointwise paired whole-market 95\% intervals.}
\label{tab:hp_confirmation_effects}
\small\setlength{\tabcolsep}{3pt}
\begin{tabular}{@{}lrr@{}}
\toprule
Environment & Common rates & Selected rates\\
\midrule
Baseline & $.277\,[.264,.289]$ & $.211\,[.175,.243]$\\
Equal budget & $.333\,[.329,.337]$ & $.336\,[.330,.342]$\\
Higher ROI & $.334\,[.298,.372]$ & $2.030\,[1.966,2.092]$\\
\bottomrule
\end{tabular}
\end{table}

Exploratory HVC-MD retains entropy mirror-descent ROI updates but
adds the same bid cap and individual budget stop. Its separately
validated rate $10T^{-1/2}$ is frozen before testing on the same
confirmation markets, not a further independent sample. Selected SC
exceeds it in aggregate value by $37.166\%$, $38.982\%$, and $13.329\%$
in the three environments, yet at least one buyer loses over $1\%$
in 24, 1, and 46 markets, respectively. Full controller definitions,
validation records, and expanded tables accompany the experimental
source package; historical summaries are kept separate.

\end{document}